# Multiple Cell Upset Statistics in Nanoscale Digital Circuits: Information Entropy Approach

G. I. Zebrev*

*National Research Nuclear University MEPHI, Kashirskoe shosse 31, 115409 Moscow, Russia*

**Corresponding author. E-mail address: gizebrev@mephi.ru*

**ABSTRACT**

The intrinsic stochasticity of Multiple Cell Upsets (MCUs) by event multiplicity in nanoscale digital memories is investigated. Even at a fixed average deposited energy, individual particle strikes exhibit irreproducible event-to-event variability driven by both classical circuit-level uncertainties and fundamental quantum mechanisms, leaving only the ensemble-averaged multiplicity macroscopically predictable. Within a first-principles framework grounded in the Maximum Entropy Principle (MaxEnt), the average deposited energy acts as an effective “radiation temperature” (analogous to noise temperature), and entropy maximization under a fixed mean multiplicity yields a non-shifted geometric (Bose–Einstein-like) distribution parameterized by the ratio of the circuit critical energy to the mean deposited energy. This formalism naturally unifies the exponential subthreshold single-bit upset regime and the quasi-linear (dose-like) MCU cross-section regime, while providing closed-form expressions for event variance and zero-truncated experimental distributions. Comparisons with heavy-ion accelerator measurements across sub-100 nm memory technologies confirm the predicted broad exponential multiplicity tails and demonstrate strong semi-quantitative agreement with the theoretical model.

## 1. Introduction

Aggressive dimensional scaling and supply voltage reduction have substantially eroded the noise immunity margins of modern digital integrated circuits (ICs) against external radiation transients [1, 2]. Commercial deeply scaled memories are particularly susceptible to Single Event Effects (SEEs) induced by cosmic, atmospheric, and terrestrial ionizing particles, as their critical charges ($Q_c$) have dropped into the sub-femtocoulomb regime—typically $Q_c \sim 10^3$–$10^4$ carriers, and as low as 0.1 fC (corresponding to a critical deposited energy $\varepsilon_c$ of only a few keV) in 65 nm SRAM cells [3, 4].

In sub-100 nm technology nodes, the physical area of an individual memory cell $a_c$ is considerably smaller than the lateral dimensions of a heavy-ion track following the ambipolar diffusion of released electron–hole pairs. Consequently, a single particle strike frequently deposits excess charge exceeding the critical threshold across several adjacent storage nodes, resulting in Multiple Cell Upsets (MCUs) [5, 6]. Even under nominally identical irradiation conditions with a fixed average Linear Energy Transfer (LET, denoted as $\Lambda$), the number of bit-flips caused by an individual ion strike—referred to as the event multiplicity $r = 0,1,2,3,$—behaves as a discrete random variable (Fig. 1).

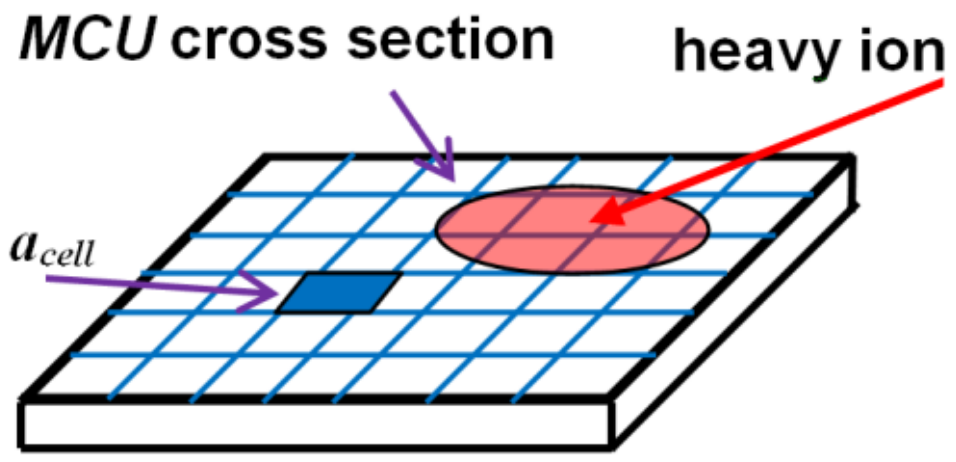

**Fig. 1.** Schematic illustration of the non-local impact of a heavy ion strike in a highly scaled memory array with cell area $a_c$, inducing simultaneous bit-flips across multiple cells [6].

Early phenomenological models sought to describe MCU multiplicity distributions using Poisson statistics. However, subsequent experimental studies on deeply scaled devices revealed prominent exponential tails extending up to multiplicities of 20 [9] and even 50 at high LETs. This broad stochastic spread severely compromises the effectiveness of conventional Error Correction Codes (ECC), making accurate statistical models of cluster multiplicity distributions essential for fault-tolerant architecture design. In this work, we establish a first-principles statistical framework based on Shannon information entropy maximization to derive the MCU multiplicity distribution and validate its predictions against experimental heavy-ion data.

## 2. Phenomenological Mean Multiplicity and Physical Stochasticity

### *2.1. Irremovable sources of event-to-event stochasticity*

Fundamentally, even under nominally identical irradiation conditions and a fixed average energy deposition, each individual ion strike is an inherently stochastic event whose exact upset multiplicity $r$ cannot be deterministically predicted. Only the ensemble-averaged multiplicity $n_\lambda$ is a well-defined, reproducible macroscopic observable for a given mean deposited energy. In this sense, the average deposited energy per strike acts as an effective “radiation temperature,” closely analogous to the concept of noise temperature in statistical radiophysics and electronics.

This irreproducible event-to-event variability stems from both classical circuit-level uncertainties and fundamental quantum mechanisms:

- **Spatial and geometric uncertainty:** Even within a uniform memory lattice, random variations in the exact strike coordinates and angle of incidence $\theta$ strongly govern charge sharing. A strike at the geometric center of a sensitive node maximizes charge collection within a single cell, whereas an inter-cell strike distributes charge across neighboring nodes. Oblique trajectories can either bypass sensitive volumes altogether or traverse an entire row of memory cells.
- **Local electrical and layout conditions**: Dynamic power-supply fluctuations caused by switching activity in adjacent logic locally modulate the critical charge threshold, while the logical data pattern (0s vs. 1s) stored in neighboring SRAM cells alters substrate electric field gradients and carrier drift paths.
- **Quantum energy straggling, Fano fluctuations, and nuclear reaction branching**: Because LET represents only a classical mean energy loss per unit path length, discrete Coulomb collisions within nanometer-scale sensitive volumes produce substantial energy-loss straggling governed by Landau–Vavilov distributions [8]. Furthermore, correlated energy partitioning between electron–hole pair generation and phonon excitation (characterized by the Fano factor) introduces non-Poissonian carrier fluctuations. For primary protons or neutrons, inelastic nuclear interactions introduce an additional quantum source of stochasticity: discrete nuclear reaction channels and branching ratios determine whether a given collision yields a low-energy recoil ($r = 0$) or a high-multiplicity secondary-ion cascade.

### *2.2. Mean multiplicity as normalized cross section*

Consider a digital memory device with total sensitive area $A$ and capacity $N_{\text{bit}}$ memory cells, such that the circuit area per bit is $a_c = A/N_{\text{bit}}$. When the device is irradiated by heavy ions with fluence $\Phi_\lambda$ at a fixed LET ($\Lambda$), the total number of ion strikes on the memory array is $N_{\text{strike}} = \Phi_\lambda A$. If $N_{\text{SBU}}$ denotes the total registered number of single-bit upsets (bit-flips), the experimentally measured mean SEU cross section per bit $\sigma_\lambda(\Lambda)$ is directly proportional to the mean multiplicity $n_\lambda$ [7]:

$$\sigma_\lambda(\Lambda) = \frac{N_{\text{SBU}}}{\Phi_\lambda N_{\text{bit}}} = \frac{N_{\text{SBU}}}{N_{\text{strike}}} \frac{A}{N_{\text{bit}}} = n_\lambda a_c \tag{1}$$

Thus, the mean multiplicity $n_\lambda$ represents the expected number of bit-flips per single ion strike and can be expressed either experimentally via the normalized cross section or mathematically as the first moment of the normalized multiplicity probability distribution $p_{r\lambda}$:

$$n_\lambda = \frac{\sigma_\lambda(\Lambda)}{a_c} = \sum_{r=0}^{\infty} r \; p_{r\lambda} \tag{2}$$

where $r = 0$ corresponds to an ion strike within the memory area that produces zero bit-flips.

## 3. Information Entropy Formalism

### *3.1. Maximum Entropy Principle (MaxEnt)*

Because specific microscopic transport details average out in simultaneous multi-cell upsets, Eq. (2) cannot be uniquely inverted to obtain $p_{r\lambda}$ without an additional statistical inference principle. Following Jaynes’ Maximum Entropy Principle [12, 13], the least-biased multiplicity distribution $p_{r\lambda}$ is obtained by maximizing Shannon’s information entropy:

$$S_\lambda = -\sum_{r=0}^{\infty} p_{r\lambda} \ln p_{r\lambda} \tag{3}$$

subject to the probability normalization condition $\sum p_{r\lambda} = 1$ and the constraint of a fixed mean multiplicity $\sum r\, p_{r\lambda} = n_\lambda$. Constructing the Lagrange functional with dimensionless multipliers $\alpha$ and $\beta_\lambda$:

$$W_\lambda = S_\lambda - \alpha \left( \sum_{r=0}^{\infty} p_{r\lambda} - 1 \right) - \beta_\lambda \left( \sum_{r=0}^{\infty} r\, p_{r\lambda} - n_\lambda \right) \tag{4}$$

and setting the variational derivative $\partial W_\lambda / \partial p_{r\lambda} = 0$ yields the non-shifted geometric distribution over multiplicity:

$$p_{r\lambda} = p_{0\lambda} e^{-\beta_\lambda r} = \left( 1 - e^{-\beta_\lambda} \right) e^{-\beta_\lambda r}, \quad r = 0,1,2,\ldots \tag{5}$$

where $p_{0\lambda} = 1 - e^{-\beta_\lambda}$ denotes the probability of an ion strike causing no upsets.

### *3.2. Thermodynamic analogy, Bose–Einstein statistics, and fluctuations*

Equation (5) is has the exact form of the canonical Gibbs distribution for a discrete system with equally spaced energy levels $r\varepsilon_c$ (analogous to a single bosonic mode with elementary excitation energy $\varepsilon_c$ at effective temperature $\Delta E$ [13]:

$$p_{r\lambda} = \frac{e^{-\beta_\lambda r}}{Z_\lambda}, \quad Z_\lambda = \sum_{r=0}^{\infty} e^{-\beta_\lambda r} = \frac{1}{1 - e^{-\beta_\lambda}}. \tag{6}$$

Evaluating the mean multiplicity via the partition function $Z_\lambda$ gives the Bose–Einstein occupancy form:

$$n_\lambda = -\frac{\partial \ln Z_\lambda}{\partial \beta_\lambda} = \frac{1}{e^{\beta_\lambda} - 1} = \left[ \exp\left( \frac{\varepsilon_c}{\Delta E} \right) - 1 \right]^{-1}. \tag{7}$$

In this statistical-thermodynamic analogy, the circuit critical energy $\varepsilon_c$ plays the role of the excitation quantum, while the mean deposited energy $\Delta E$ acts as an effective 'radiation temperature' ($\beta_\lambda = \varepsilon_c / \Delta E$). Defining a dimensionless free energy $f_\lambda = -\beta_\lambda^{-1} \ln Z_\lambda$, the Shannon entropy per ion strike takes the closed form:

$$s_\lambda = (1 + n_\lambda) \ln (1 + n_\lambda) - n_\lambda \ln n_\lambda \tag{8}$$

Furthermore, applying the Einstein fluctuation formula determines the variance of the upset multiplicity per strike:

$$\langle \Delta n_\lambda^2 \rangle = \langle n_\lambda^2 \rangle - n_\lambda^2 = \frac{1}{4 \sinh^2 (\varepsilon_c / 2 \Delta E)} = n_\lambda + n_\lambda^2 \tag{9}$$

In the low-LET subthreshold limit ($n_\lambda \ll 1$), Eq. (9) reduces to $\langle \Delta n_\lambda^2 \rangle \cong n_\lambda$, recovering classical Poisson statistics. Conversely, in the high-LET MCU regime ($n_\lambda \gg 1$), the variance scales quadratically as $\langle \Delta n_\lambda^2 \rangle \cong n_\lambda^2$, accounting for the wide event-to-event fluctuations observed experimentally.

### *3.3. Zero-truncated experimental multiplicity distribution*

In heavy-ion accelerator experiments, zero-upset strikes ($r = 0$) are indistinguishable from non-events and are not directly recorded; only events with $r \geq 1$ are registered. Conditioning Eq. (5) on non-zero events yields the zero-truncated geometric distribution:

$$P_r^* = \frac{p_{r\lambda}}{1 - p_{0\lambda}} = \frac{1}{\bar{n}} \left( \frac{\bar{n}}{1 + \bar{n}} \right)^r, \quad r = 1,2,3,\ldots \tag{10}$$

where $\bar{n} \equiv n_\lambda$. Accordingly, the experimentally measured fraction of total bit-flips occurring in clusters of multiplicity $r$ is given by $F_r(\Lambda, \Lambda_c) = r\, P_r^*$.

## 4. Model Validation and Comparison with Experimental Data

### *4.1. Mean cross-section dependence on LET*

Within the thin sensitive volume approximation, the average energy deposited by an ion with LET $\Lambda$ incident at angle $\theta$ relative to the surface normal is $\Delta E(\theta) = \Lambda \rho_{\text{Si}} t_{\text{eff}} / \cos\theta$, where $\rho_{\text{Si}} \cong 2.33 \text{ g/cm}^3$ is the silicon mass density and $t_{\text{eff}}$ is the effective thickness of the sensitive layer (typically tens of nanometers). Substituting $\Delta E(\theta)$ into Eq. (7) yields the angular-dependent SEU/MCU cross section per bit:

$$\begin{aligned}
\sigma(\Lambda, \theta) &= \frac{a_c}{\exp\left( \frac{2\Lambda_c}{\Lambda} \cos\theta \right) - 1} \\
&\cong \begin{cases} \dfrac{K_d}{\cos\theta} (\Lambda - \Lambda_c \cos\theta), & \Lambda > \Lambda_c \\ a_c \exp\left( -\dfrac{2\Lambda_c}{\Lambda} \cos\theta \right), & \Lambda < \Lambda_c \end{cases}
\end{aligned} \tag{11}$$

where $\Lambda_c = \varepsilon_c / (2 \rho_{\text{Si}} t_{\text{eff}})$ is the critical LET and $K_d \cong a_c / (2\Lambda_c)$ is the linear slope at normal incidence ($\theta = 0^\circ$). Equation (11) smoothly bridges both the exponential subthreshold Single Bit Upset (SBU, $\sigma < a_c$) mode at low LETs and the quasi-linear MCU ($\sigma \geq a_c$) mode at high LETs. Figure 2 illustrates the agreement of Eq. (11) with experimental cross-section data for the Atmel AT60142F SRAM ($K_d = 1.17 \times 10^{-9}$ mg/MeV, $\Lambda_c = 0.5 \text{ MeV} \cdot \text{cm}^2/\text{mg}$) across both logarithmic and linear scales.

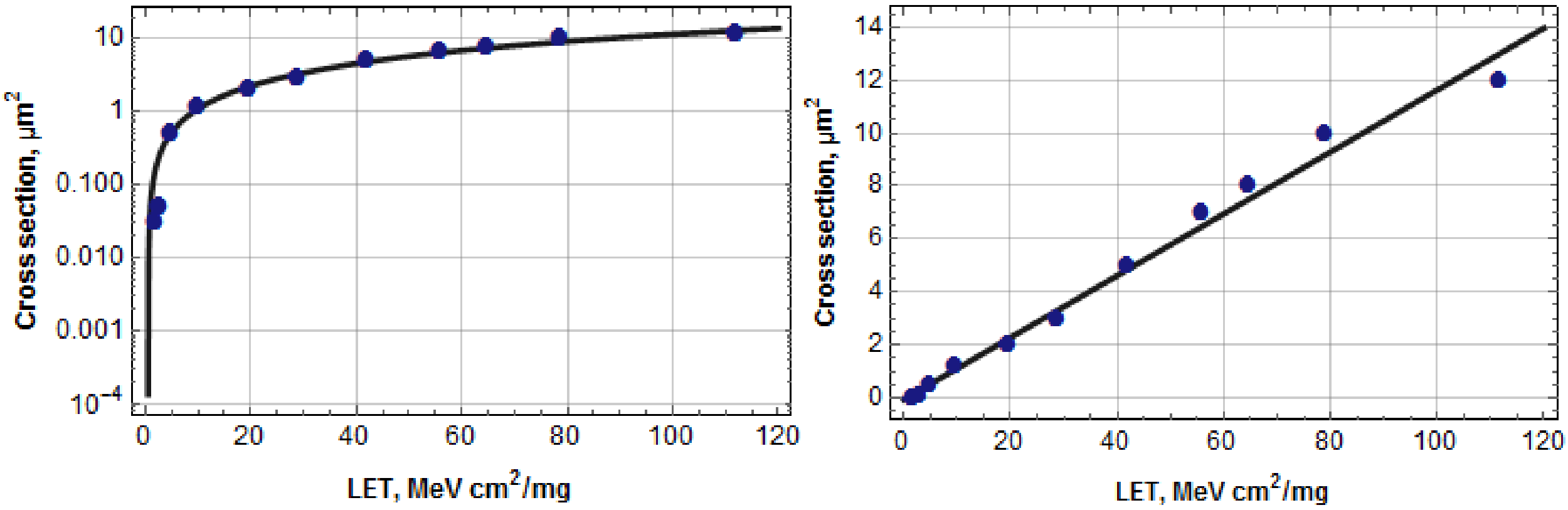

(a) (b)

**Fig. 2.** Comparison of Eq. (11) with experimental heavy-ion cross-section data for the Atmel AT60142F SRAM on (a) logarithmic and (b) linear scales ($K_d = 1.17 \times 10^{-9}$ mg/MeV, $\Lambda_c = 0.5 \text{ MeV} \cdot \text{cm}^2/\text{mg}$).

### *4.2. Multiplicity distributions and exponential tails*

To test the predictive capability of Eq. (10), theoretical calculations were compared with experimental heavy-ion multiplicity distributions across multiple technology nodes and ion species (Ne, Ar, Kr, and Xe):

1. Linear scale comparison (Fig. 3): Experimental failure distributions as a function of multiplicity for Ar ($15 \text{ MeV} \cdot \text{cm}^2/\text{mg}$), Kr ($41 \text{ MeV} \cdot \text{cm}^2/\text{mg}$), and Xe ($69 \text{ MeV} \cdot \text{cm}^2/\text{mg}$) ions [7] exhibit a systematic shift of the distribution mode and progressive broadening toward higher multiplicities as LET increases. The MaxEnt simulation reproduces both the peak positions and overall shapes with strong semi-quantitative accuracy.

2. Logarithmic scale and exponential tails (Fig. 4): Experimental distributions measured on 40 nm CMOS memories (obtained in collaboration with NIICP) [9], as well as high-LET CERN heavy-ion datasets [10], confirm that multiplicity distributions follow straight exponential tails on a semi-logarithmic scale, extending up to $r = 20–50$.

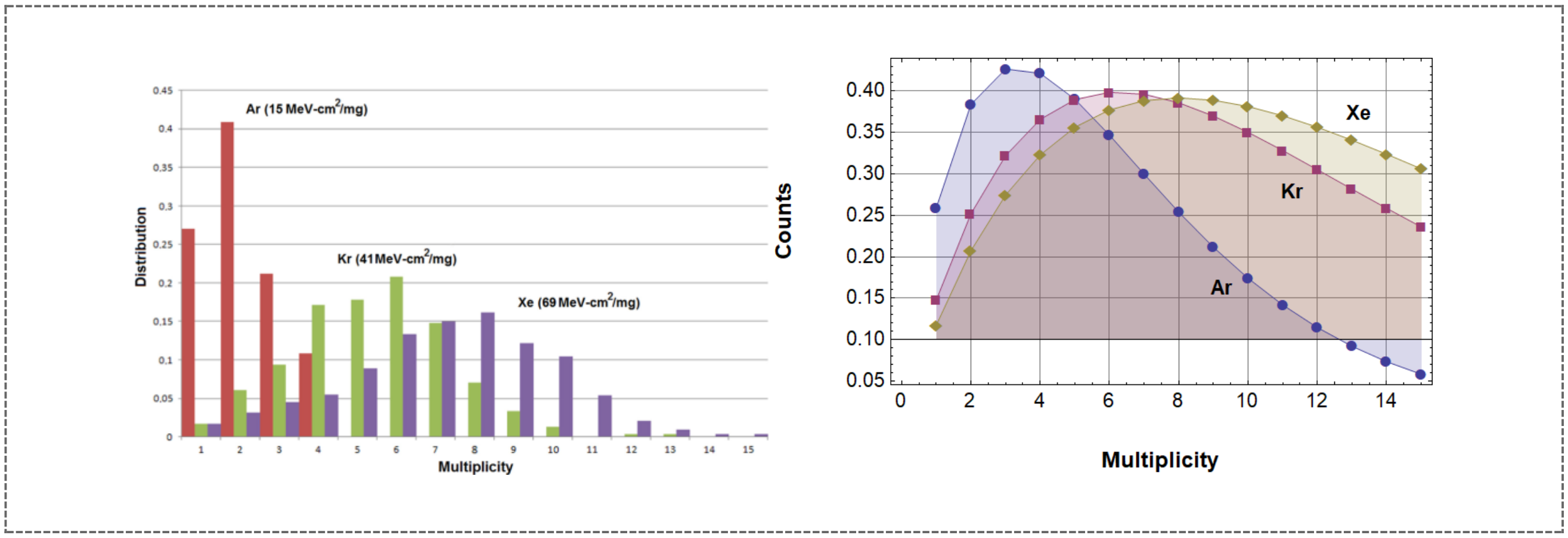

**(a)** **(b)**

**Fig. 3.** Comparison of (a) experimental multiplicity distributions [7] for Ar ($15\ \mathrm{MeV \cdot cm^2/mg}$), Kr ($41\ \mathrm{MeV \cdot cm^2/mg}$), and Xe ($69\ \mathrm{MeV \cdot cm^2/mg}$) ions with (b) MaxEnt model calculations on a linear scale.

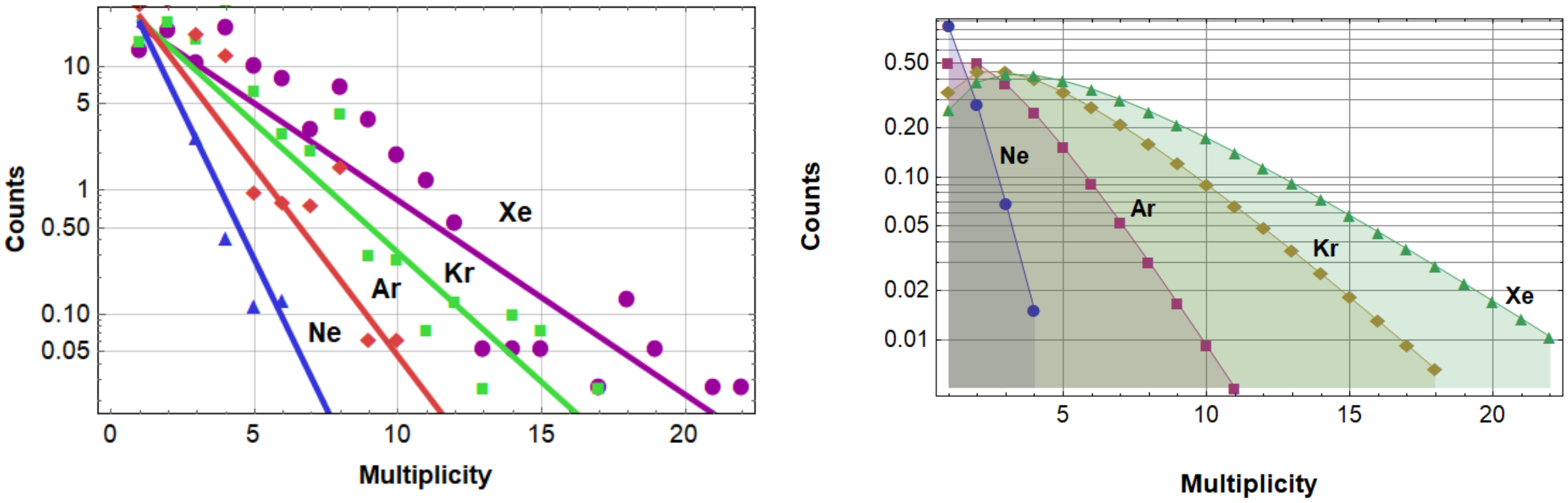

(a) (b)

**Fig. 4.** Comparison of (a) experimental multiplicity distributions for 40 nm devices under Ne, Ar, Kr, and Xe irradiation [9] with (b) simulated distributions on a semi-logarithmic scale demonstrating broad exponential tails.

At large multiplicities ($r \gg 1$), the inverse logarithmic slope $B$ of the distribution $F_r$ is nearly constant and directly encodes the ratio of the incident ion LET to the critical LET:

$$B \equiv -\frac{dr}{d(\log_{10} F_r)} = -\ln(10)\frac{dr}{d(\ln F_r)} \cong \frac{\Lambda}{2\Lambda_c} \tag{12}$$

In the 40 nm experimental data (Fig. 4a), the measured slope parameter $B$ increases systematically with ion LET from $B \sim 2\ \mathrm{dec}^{-1}$ for Ne ions up to $B \sim 10\ \mathrm{dec}^{-1}$ for Xe ions. The experimental values of $B$ are somewhat lower than the asymptotic upper bound $\Lambda/(2\Lambda_c)$ predicted by Eq. (12). This discrepancy is attributed to finite ion fluence during accelerator testing: due to limited total upset statistics, the extreme high-multiplicity tails of the distribution remain partially unpopulated.

## 5. Conclusion

By applying the Maximum Entropy Principle to single-event upset statistics, we derived a physically grounded geometric (Bose–Einstein) distribution for MCU multiplicities in nanoscale circuits. Within this thermodynamic analogy, the circuit critical energy acts as an elementary excitation quantum and the average deposited energy serves as an effective radiation temperature. The resulting formalism unifies the exponential subthreshold SBU regime and the linear high-LET MCU cross-section regime within a single analytical expression and accurately reproduces the broad exponential multiplicity tails observed in 40 nm and 65 nm memories.